\documentclass{biophys-new}
\usepackage[utf8]{inputenc}
\usepackage{graphicx}
\usepackage[colorlinks,allcolors=cyan!70!black]{hyperref}

\usepackage{xr-hyper}

\usepackage{lipsum}
\usepackage{cleveref}
\crefname{equation}{eq.}{eqs.}
\Crefname{equation}{Eq.}{Eqs.}

\newcommand{\ba}{\begin{align}}
\newcommand{\ea}{\end{align}}

\title{{Dynamical Response of the Cell Nucleus to Osmotic Shock}}
\runningtitle{Dynamical Response of the Cell Nucleus} 

\author[1]{Biplab Kumar Mandal}
\author[2]{Dan Deviri}
\author[3,*]{Samuel Safran}
\runningauthor{Mandal and Deviri} 

\affil[1, 2, 3]{Weizmann Institute of Science, Rehovot, Israel}

\corrauthor[*]{sam.safran@weizmann.ac.il}

\papertype{Article}

\begin{document}

\begin{frontmatter}

\begin{abstract}
We formulate a minimal theoretical model to study the relaxation dynamics of a cell nucleus following osmotic shock. The osmotic shock is envisioned to be generated in experiments by altering the concentration of polyethylene glycol (PEG) molecules in the external buffer  surrounding the nucleus. Our model couples  water permeation and nuclear active-protein concentration, whose effects on nuclear size are resisted by both  persistent and decaying  Maxwell stresses.  By linearizing the dynamical equations for the nuclear radius, protein concentrations and elastic stresses around their post-shock steady-state values, we analytically quantify the coupled dynamics which  capture the time evolution of the system. This allows us to identify the scaling of the relaxation times that govern the dynamics and predict the characteristic scaling  of each time on the steady-state nuclear size $R^*$.  This dependence can resolve the multiple relaxation times that may be observed in osmotic shock experiments on isolated nuclei.
\end{abstract}

\begin{sigstatement}
The size of animal cell nuclei constrains the chromosomes within and influences their spatial organization. This, in turn, can affect gene expression. We present a model of the dynamics of nuclear size regulation as the surrounding buffer conditions change and predict the effects of actively transported proteins, macromolecules in the buffer, and the mechanics of the nuclear lamina. Our predictions for the leading dependence of the characteristic relaxation times on nuclear size are robust consequences of the physical mechanisms included in the model and do not depend on the detailed values of its microscopic parameters. This facilitates comparison with experiments on osmotic stress response of nuclei and thus provides information on the dynamics.
\end{sigstatement}
\end{frontmatter}

\section*{Introduction}
\label{sec:introduction}

The cell nucleus is a mechanically sensitive organelle whose shape and size substantially influence  cellular organization and function, such as chromatin organization~\cite{Versaevel2012, Damodaran2018} and gene expression~\cite{Thomas2002,LeBerre2012}. The changes of volume observed in the cell nucleus during cell growth, differentiation, and migration~\cite{Katiyar2019, Li2024, Stoeberl2024} are, in part, due to the physical response of the nucleus to mechanical and osmotic perturbations~\cite{Pennacchio2024, Finan2008}. Previous studies have focused on the nucleus-to-cytoplasm (N/C) volume ratio~\cite{Neumann2007,Jorgensen2007,Willis2016}, which is also closely related to cellular organization and  growth. However, the interplay of the various physical mechanisms that govern the dynamics of nuclear size regulation is less well understood. Quantifying  the dynamics of nuclear size regulation begins with the identification of  the primary physical mechanisms involved.  One way to do this for nuclei in an in-vitro environment is to measure how they respond to changes in their environment and  relax towards a new steady state.

One important mechanism that governs nuclear size regulation is the balance between the difference in osmotic pressure across the nuclear envelope (which can swell or shrink the  nucleus)  and  the mechanical restoring forces~\cite{Dahl2005, Deviri2022, Lemiere2022, Bai2025, Neumann2007}. Perturbing the surroundings of the nucleus then modifies this balance, which leads to an influx or efflux of the water causing nuclear swelling or shrinking. Nuclear pore complexes (NPC) provide the main transport pathways for the exchange of both the proteins and water molecules between the nucleoplasm and cytoplasm~\cite{Terry2007,Fahrenkrog2003,Beck2016}. Protein transport changes the protein concentration inside the nucleoplasm thus modifying the osmotic pressure difference across the nuclear envelope and the resulting water permeation~\cite{Deviri2022,Lemiere2022}. In turn, water permeation modifies the protein concentration within the nucleus, again changing the osmotic pressure balance. Thus, both protein transport and water permeation are dynamically coupled through changes in the nuclear volume and osmotic pressure. Changes in volume from an initial steady state are opposed by the mechanical resistance of the nuclear envelope. In recent years both theoretical and experimental ~\cite{Deviri2022, Lemiere2022} approaches quantified the individual roles of osmotic pressure balance, nucleo-cytoplasmic transport, and nuclear mechanics. However, those studies did not study  how these mechanisms \textit{collectively} function to govern  nuclear size regulation which is the focus of the research presented here. 


The nuclear envelope is mechanically supported by the nuclear lamina, a thin (10–30 nm-thick) meshwork of lamin filaments located beneath the inner nuclear membrane~\cite{Wong2021, Xie2017}. This complex meshwork gives rise to a force that resists  nuclear deformations~\cite{Lammerding2006, Stephens2017}. The lamin layer can respond to such forces by either expanding or compressing or by rearrangements of the lamin meshwork~\cite{Francis2026,pfeifer2022gaussian} . Furthermore,  lamin molecules can  exchange between the lamina and their own nucleoplasmic pool, although this process is very slow (on the order of hours)~\cite{moir2000nuclear, Goldman1992} and will be ignored here. Two types of mechanical responses can operate on different timescales for the response of the lamina. Based on experiments that measure a laminar stress that decays to zero in steady-state~\cite{Swift2013}, we conceptualize the mechanics in terms of a compressible fluid layer with two types of responses:  (i) a persistent  (generally constant at long times), elastic response to stretching or compression and (ii) a time-dependent, viscoelastic relaxation which is Maxwell-like, by which the stresses due to molecular rearrangements decay to zero at long times. This is consistent with the experiments of ~\cite{Swift2013,wintner2020unified}; the model assumed by Ref. ~\cite{alisafaei2019regulation} considers a solid layer with a long-time shear modulus. The model and scaling analysis presented here include the mechanical response of the nucleus to the osmotic changes and water transport described above to predict the dynamics of nuclear size relaxation to steady-state after a sudden change in osmotic conditions (osmotic shock). Our analytical  results predict the scaling of nuclear relaxation as a function of the steady-state nuclear radius after the osmotic shock.


This paper begins with the formulation of a minimal theoretical model to study the relaxation dynamics of a cell nucleus following an osmotic shock. The osmotic shock is envisioned to be generated in experiments by altering the concentration of polyethylene glycol (PEG) molecules in the external buffer  surrounding the nucleus. We further consider that PEG is excluded from the nucleus due to its large molecular size. Our model couples  water permeation and  active-protein concentration, whose effects on nuclear size are resisted by   both the persistent and   Maxwell stresses.  By linearizing the dynamical equations for the nuclear radius, protein concentration and elastic stresses around their post-shock steady-state values, we quantify the coupled dynamics which  captures the time evolution of the system. This allows us to identify the eigenvalues (relaxation times) that govern the dynamics. Of particular importance is their dependence on the steady-state nuclear size $R^*$. In general, we predict that the relaxation time of the nuclear radius varies quadratically with $R^*$ while the proteins relax linearly with $R^*$. In contrast, the Maxwell relaxation time converges to a finite value, with corrections of order $a/R^*$. We also consider  NPC-mediated water permeation and protein transport in two \textit{limiting} cases: (1) constant hydraulic conductance per unit nuclear surface area and (2) constant total hydraulic conductance with fixed single-pore conductance. 


\begin{figure}[htbp]
    \centering
    \includegraphics[
        width=0.65\textwidth,
        keepaspectratio
    ]{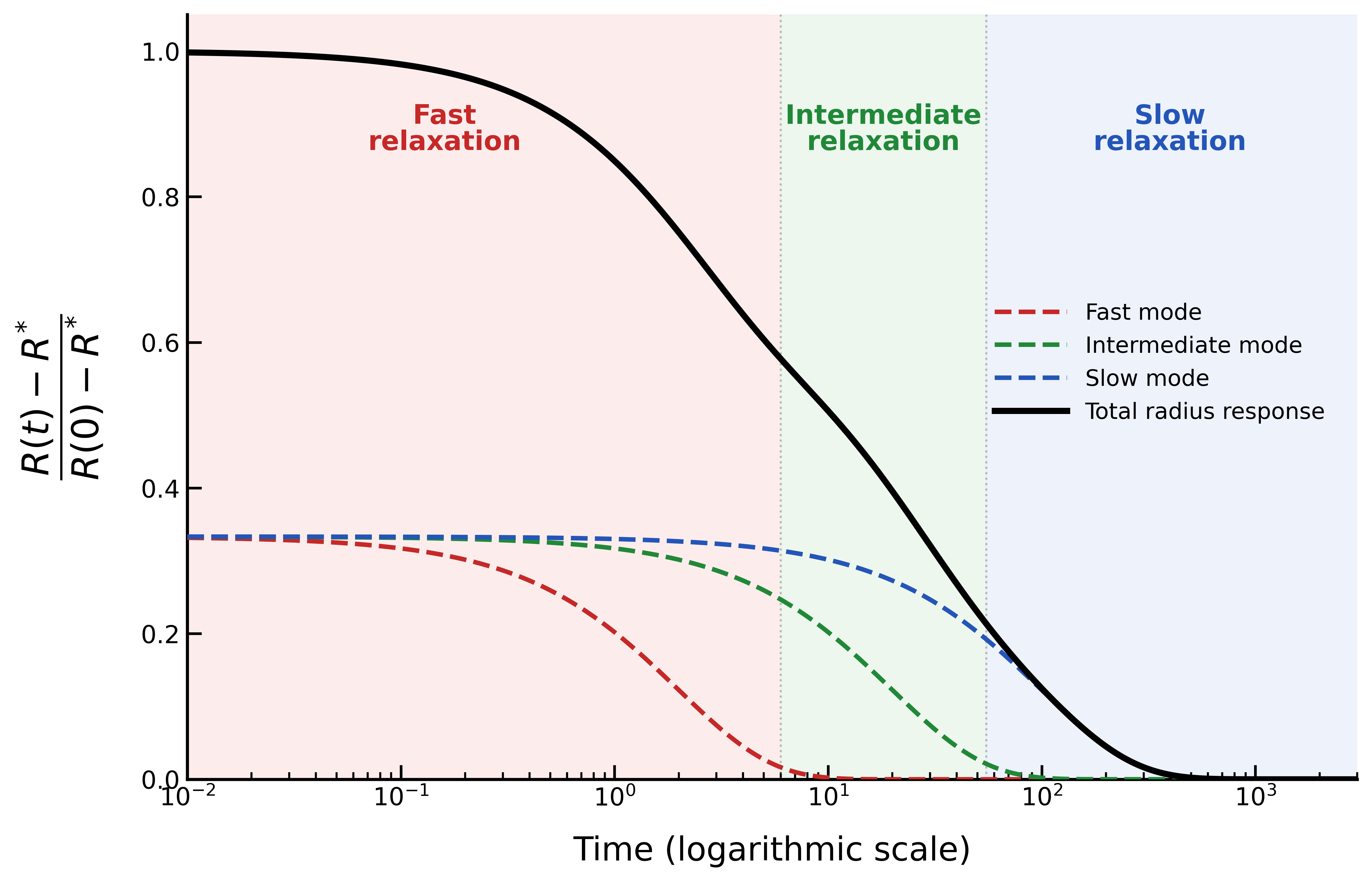}
    \caption{\textbf{Schematic representation of multiscale nuclear relaxation following an osmotic perturbation:}
The normalized nuclear deviation, $\left[R(t)-R^*\right]/\left[R(0)-R^*\right]$, is plotted against a logarithmic timescale. This illustrates the separation of the three characteristic timescales. The black curve represents the total nuclear response, and the other colored curves represent the individual characteristic times corresponding to fast, intermediate, and slow eigenmodes. These time scales arise from the coupled dynamics of the nuclear radius, protein concentration, and Maxwell stress. The fast mode decays at short times,  while the slow modes dominate the long time response, with the intermediate time scale between them. The shaded regions schematically illustrate the corresponding decay regimes and not distinct physical processes acting independently or sequentially.}
    \label{fig:figure1}
\end{figure}

Our main result is illustrated schematically in Fig.~\ref{fig:figure1}.
The time-dependent relaxation of the nuclear radius $R(t)$ to its steady-state value $R^*$ after osmotic shock comprises three characteristic relaxation modes as explained in the following section. Such  multiscale behavior would be reflected in the experimental measurements of the nuclear size after osmotic shock.  In Fig.~\ref{fig:figure1} the normalized nuclear size, $\left[R(t)-R^*\right]/\left[R(0)-R^*\right]$ which varies from 1 to 0 as time increases, is plotted against a logarithmic timescale. The total nuclear radial dynamical response includes three single-exponential (at late times) contributions, due to the coupling of the radial, protein transport, and Maxwell relaxation modes. Each of these  modes, with its individual exponential relaxation time scale, is also illustrated separately. At early times the normalized radius dynamics includes contributions from all three modes, but the intermediate and slow mode contributions are approximately constant.  Thus, the decay is due to the fastest mode. After the fastest mode decays to its steady-state value, the intermediate mode is responsible for the dynamics, followed by the slowest mode.  At sufficiently large times, only the slowest mode dominates the  exponential decay of the nucleus to its new, post-shock, steady-state value. As discussed below, the slowest mode is predominantly associated with water permeation and persistent laminar elasticity, the intermediate one with protein dynamics and the fastest with Maxwell stress relaxation of the lamina. Thus, experimental measurements of these dynamical regimes quantify the scaling of the various relaxation times with the steady-state nuclear radius.

\section*{Methods}
\label{sec:model}
\subsection*{Model System}
In this paper, we predict the nuclear size dynamics following osmotic shock, a very fast change in the concentration of a solute such as PEG (which does not enter the nucleus) and show how such experiments can provide information on the time scales relevant to the dynamics of actively transported proteins  and lamin viscoelasticity.  The system initially is at steady-state for a certain value of the PEG concentration which is then rapidly changed. The nuclear size then relaxes to a new steady-state and we predict quantitatively how the time dependence of this relaxation depends on the lamina and the dynamics of actively transported proteins.  

The theoretical scenario envisions isolated nuclei suspended in cell-free cytoplasmic extract prepared by lysing cells from the same cell population, and forming a cytoplasmic extract in which the intact nuclei are suspended. Then, PEG is added without further dilution. For simplicity, we assume that the volume of the buffer made of cytoplasmic extract is much larger than the total volume of nuclei. This condition can be created experimentally by removing many of the nuclei (except one) during the preparation of the extract, so that the cytoplasm is produced from a number of cells larger than that of the nuclei. Before lysis, proteins that shuttle between nucleus and cytoplasm generally possess cytoplasmic pools, even when strongly enriched in nuclei. Subject to losses during fractionation, the resulting extract may therefore contain free and complex forms of many endogenous nuclear cargoes, together with import receptors and soluble transport cofactors. The nuclear fraction removed during preparation contains the strongly nuclear-enriched species as well as those that are cytoplasmically enriched but also present in the nucleus. The envisioned theoretical scenario allows us to treat the concentration of actively transported proteins in the buffer (comprising the cytoplasms of many cells) as fixed and we denote this concentration as $c_{\rm{out}}^*$.

The system is then perturbed by varying the concentration of polyethylene glycol (PEG). Since PEG is excluded from the nuclei due to its large molecular size and its non-association with nuclear transport molecules, increasing its concentration in the surrounding medium drives water out of the nuclei, which leads to shrinkage of the nucleus. Conversely, a decrease in PEG concentration promotes  water influx and swelling of the nuclei. The subsequent evolution of nuclear size is governed by the interplay of water permeation, the concentration of actively transported proteins, and the mechanical response of the nuclear lamina. While we envision a system of many nuclei in the cell-free cytoplasmic buffer, we neglect interactions of these nuclei and focus on the dynamics of a single nucleus; this is appropriate in a dilute limit where the concentration of nuclei is small, but the buffer volume per nucleus is finite. 

\subsection*{Theoretical model}
\begin{figure}
    \centering
    \includegraphics[width=0.80\linewidth]{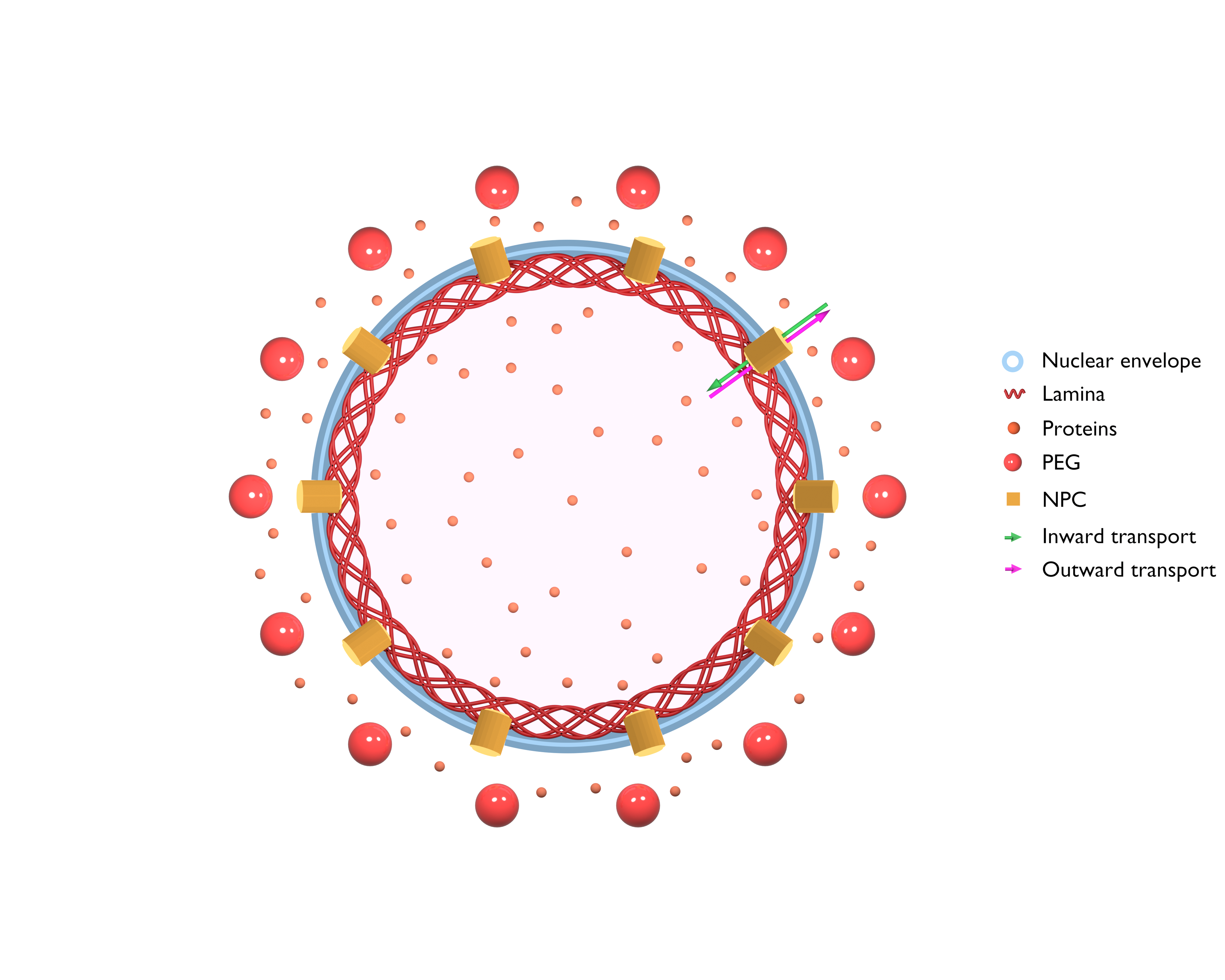}
    \caption{\textbf{Schematic illustrations of nuclear protein transport:} 
The isolated nucleus is surrounded by the blue envelope. The red mesh underneath the nuclear envelope is the nuclear lamina. The yellow cylinder represents the nuclear pore complexes (NPC), through which the protein molecules (small orange spheres) are actively transported from the nucleoplasm to the 
 surrounding buffer. The  arrows represent the directions of nuclear import and export. The large, red spheres outside the nucleus represent the polyethylene glycol (PEG) molecules, which are excluded from the nucleus. Water molecules and small proteins are not shown explicitly in the schematic for the sake of simplicity.
}
    \label{fig:nucleus}
\end{figure}

For simplicity, we consider a nucleus that maintains a nearly spherical shape of radius $R$ at all times $t$. The nucleus undergoes a small perturbation from its mechanical and osmotic equilibrium. Therefore the primary dynamical variable of our model and the experimental observable is the nuclear radius $R(t)$. The time rate of change of the nuclear radius is  determined by the total osmotic pressure that acts on the nucleus. This depends on the PEG osmotic pressure and water transport, the intranuclear protein osmotic pressure, which in the dilute limit is proportional to the concentration of the proteins localized to the nucleus $c_{\mathrm{in}}(t)$.  In the cell-free buffer prepared from the cells themselves, the concentration of actively transported protein outside the nucleus is  $c^*_{\mathrm{out}}$. Active transport fixes the ratio of the steady-state values of $c_{\mathrm{in}}(t)$ and $c^*_{\mathrm{out}}$. In  addition to the PEG and the actively transported proteins, the lamin layer has a mechanical pressure response to the nuclear area changes caused by water transport. One such response persists at long times due to steady-state changes in $R(t)$ that cause an overall compression or expansion of the lamin layer compared to its initial value. This long-time response may be modulated by the exchange of lamins with the nucleoplasmic pool, which occurs on a timescale on the order  of hours ~\cite{moir2000nuclear, Goldman1992}. Since this timescale is much longer than the experimental timescales discussed in this work,  we neglect this very long time scale  process in our model. In addition, there is a laminar elastic response which vanishes at long times as the lamina molecules reorganize (even at constant area)  in response to the change in the nuclear radius. This viscoelastic stress is denoted by $\sigma_{\mathrm{M}}(t)$ and is  modeled by the Maxwell theory of simple exponential relaxation so that $\sigma_{\mathrm{M}}(t)$ vanishes at long times in steady state. We note that this models the \textit{affine} response of the lamin layer to increases or decreases in the nuclear spherical radius as a viscoelastic fluid. Since we focus on affine deformations, we can avoid characterizing shape changes and shear modes. Other theories focused on the shear response and modeled the lamina as a \textit{solid} layer with a non-zero long-time shear modulus ~\cite{alisafaei2019regulation}.  In contrast the viscoelastic, fluid-like response and the exponential Maxwell stress relaxation used in our model are motivated by nuclear aspiration experiments \cite{Swift2013}.  The model is depicted schematically in Fig.~\ref{fig:nucleus}.

After osmotic shock, the long-time steady-state of the nucleus is denoted by the steady-state values of the dynamical variables $R^{*}$, the concentrations of the actively transported proteins, $c_{\rm{in}}^{*}$, $c_{\rm{out}}^{*}$ (which is fixed by the buffer preparation but not modified otherwise), and the Maxwell stress $\sigma_{\mathrm{M}}^{*}$ (which vanishes at steady-state).  It is useful to also write the deviations of these quantities from their steady-state values at any time $t$, as $\delta R (t) = R(t)-R^{*}$, $\delta c_{\mathrm{in}}(t) = c(t)-c_{\mathrm{in}}^{*}$ and $\delta \sigma_{\mathrm{M}}(t) = \sigma_{\mathrm{M}}(t)-\sigma_{\mathrm{M}}^{*}$. The concentration of PEG in the buffer ($c_{\rm{PEG}}$) is constant right after the osmotic shock in which its value is rapidly changed from the initial value of the PEG concentration. We next formulate and discuss the governing equations for these coupled dynamics of the nuclear radius, concentrations of the actively transported proteins, and laminar stress. 

\subsection*{Radius dynamics}  
We denote the number of nuclear pore complexes (NPC) $N_{\rm NPC}$ through which both the hydraulic permeation of water~\cite{Deviri2022, hoffmann2025nuclear} and protein transport occur in response to osmotic pressure changes. The hydraulic conductance is a measure of how easily water can flow, at low Reynolds number, through each NPC when there is a total pressure difference $\Delta \Pi$, between the inside and outside the nucleus which arises from both osmotic and hydraulic terms as explained below.  The conductance per NPC, $g_{\rm NPC}(R)$, is defined via Darcy's law ~\cite{rowat2006mechanical,hoffmann2025nuclear} by $J=g_{\rm NPC}(R) \, \Delta \Pi$ where $J$ is the volumetric flow rate (volume of fluid per unit time). Thus, $g_{\rm NPC}(R)$, has dimension $ \mathrm{m^3\,Pa^{-1}\,s^{-1}}$.  We consider that $g_{\rm NPC}$ depends on the nuclear radius because the deformation of the nuclear envelope may alter the effective transport properties of the NPC, for instance, through changes in pore geometry, permeability, or local membrane tension. Subsequently, this effect is treated phenomenologically rather than attributed to a specific microscopic mechanism. With these definitions the dynamical equation for the flow of nuclear volume is written: 
\begin{align}
\frac{dV}{dt} = N_{\rm NPC}(R)\,g_{\rm NPC}(R)\, \Delta \Pi \left( R,c_{\rm in},\sigma_{\rm M};t \right).
\label{eq:dvdt_water}
\end{align}
Using $dV/dt=4 \pi R^{2}\dot{R}$ , we find:
\begin{align}
\dot R = \frac{N_{\rm NPC}(R)g_{\rm NPC}(R)}{4\pi R^2} \Delta \Pi.
\label{dynamicsgeneral}
\end{align}
The time rate of change of the nuclear radius due to water transport through the NPC is thus proportional to the number of NPC, the hydraulic conductance of each NPC and the osmotic pressure difference. The nuclear envelope is multilayered comprising two lipid bilayers (inner and outer membranes) with A and B type lamin mesh networks  on the nuclear side of the double membranes; the lamin provides the structural support for the inner membrane. In general, water exchange could occur in between the nucleus and cytoplasm through the NPC, the lamin network itself,  as well as the lipid bilayer region of the nuclear envelope. However, based on Ref.~\cite{hoffmann2025nuclear}, we take the transport of water through the NPC to be faster than through the lamin or bilayers. We thus model  NPC-mediated permeation as the most effective, low-resistance pathway for water permeation. The hydraulic conductance per NPC, $g_{\rm NPC}(R)$, is defined through Darcy's law ~\cite{rowat2006mechanical,hoffmann2025nuclear} as $J_{\rm w} = g_{\rm NPC}(R)\Delta\Pi$ where $J_{\rm w}$ is the water flux (volume per unit time with units $\rm{m}^{3}/\rm{s}$) through one NPC.


The number of pore complexes multiplied by the hydraulic conductance of one NPC is, $N_{\rm NPC}(R) \, g_{\rm{NPC}}$, which determines the \textit{total} hydraulic conductance of the nuclear envelope. We explicitly consider two limiting scenarios: (1) The number of NPC is fixed, but (i) water permeation occurs uniformly through the entire nuclear envelope, or (ii) the hydraulic conductance $g_{\rm NPC}$ increases with the nuclear stretch (and hence with nuclear surface area $\propto$ $R^{*2}$) due to changes in the NPC radius with stretch ~\cite{hoffmann2025nuclear}. Thus in  (ii), $g_{\rm NPC}(R) = g_0 \left( \frac{R}{R_0} \right)^2$, which gives, $N_{\rm NPC}g_{\rm NPC}(R) = 4\pi R^2\rho_{0}^{\rm NPC}g_0$, where $g_0$ is the hydraulic conductance of a single NPC at the reference radius $R_0$, and $\rho_{0}^{\rm NPC}$ is the corresponding reference NPC surface density: where $\rho_0^{\rm{NPC}}=N_{\rm NPC}/(4 \pi R_0^2)$. In this case, the total hydraulic conductance scales with the nuclear surface area. Scenarios (1i) and (1ii) are mathematically equivalent in terms of having a constant hydraulic conductance per unit nuclear surface area with a fixed number of NPC during the nuclear relaxation timescale, since the actual change in the number of NPC during this timescale is expected to be very slow since it involves protein translation, assembly, and incorporation into the nucleus. Thus here, for mathematical simplicity we combine scenarios (i) and (ii) above and express water permeation in terms of a constant hydraulic conductance per unit surface area, $\gamma=\rho_0^{\rm NPC}g_0$, so that the total hydraulic conductance is: $N_{\rm NPC}(R)\, g_{\rm{NPC}}(R)=4\pi R^2 \, \rho_0^{\rm NPC} g_0 $, where $\rho_0^{\rm NPC}$ and $g_0$ are taken to be constants. We emphasize that this is just a mathematical \textit{equivalence} and a compact way to express the scaling behavior of both scenarios (i) and (ii) above.

The other limiting scenario (2) is described in the Supporting Material (SM).  There we consider the case of a constant number of NPC with \textit{no} increase in the hydraulic conductance $g_{\rm{0}}$ and no transport occurring through the rest of the nuclear envelope, except through the NPC. We thus call scenario (2) the case of constant total hydraulic conductance with fixed single-pore conductance.  

We now return to scenario (1) of constant hydraulic conductance per unit surface area, which is the common mathematically equivalent scenario of (1i) and (1ii) above.  Thus, all the dependence on the nuclear radius enters via the relation of total hydraulic conductance with nuclear surface area.  In short, the \textit{total} hydraulic conductance ($4\pi R^2 \, \rho_0^{\rm NPC} g_0 $) scales with the surface area, and the resulting hydraulic conductance per unit area, ($\gamma=\rho_0^{\rm NPC} g_0 $), is a constant.
We then write:
\begin{equation}
\dot R = \gamma \, \Delta \Pi, \quad{\text{where}} \quad \gamma=\rho_0^{\rm NPC} \, g_0
\label{eq:R_dot}
\end{equation}
The driving pressure term $\Delta \Pi$ is the net \textit{total} pressure imbalance  which governs the radius dynamics. This includes terms in the osmotic pressure differences that favor expansion and those that favor compression of the nucleus. The PEG always favors compression, while the laminar mechanics can favor either effect. Similarly, the osmotic pressure difference of the actively transported proteins can favor either expansion or compression depending on whether $c_{\mathrm{in}}$ is greater or less than $c^*_{\mathrm{out}}$.

We now write an expression for the total pressure difference $ \Delta \Pi$. 
 \begin{align}
    \Delta \Pi = k_BT(c_{\mathrm{in}}-c^*_{\mathrm{out}}-c_{\mathrm{PEG}}) -\Pi_{\mathrm{P}}(R)-\Pi_{\mathrm{M}}.
    \label{eq:Delta_P2}
\end{align}
Here, $\Delta \Pi$ is the total pressure difference between the nucleus and the buffer. This includes an osmotic pressure term which depends linearly (for dilute solutions) on the concentrations of the proteins and the PEG, as well as two mechanical terms.
The term $\Pi_{\mathrm{P}}(R)$ is the \textit{mechanical} pressure difference due to the persistent laminar stress which originates in its average stretching or compression $\sigma_{\rm P}(R)$, where the Laplace law~\cite{Deviri2022} relates the stress to the pressure by  $\Pi_{\mathrm{P}}(R)=(2/R) \, \sigma_{\rm P}(R)$. For the Maxwell relaxation stress $\sigma_\mathrm{M}(R)$, the corresponding Laplace \textit{mechanical}  pressure  $\Pi_{\mathrm{M}}(R)=(2/R) \, \sigma_\mathrm{M}(R)$.
Since the \textit{total} hydraulic conductivity per unit area $\gamma>0$, \(\Delta \Pi>0\) produces expansion, whereas \(\Delta \Pi<0\) governs contraction through \Cref{eq:R_dot}. The physical origins of the persistent and Maxwell contributions are discussed in the following subsections.

\subsection*{Protein dynamics} 
The radius dynamics is coupled to the evolution of the difference in the internal and fixed, external concentrations of the actively transported proteins, $c_{\mathrm{in}}(t)$ and $c^*_{\rm{out}}$ respectively. Henceforth, for brevity, we omit the words actively transported and call them the protein concentrations. The time evolution of the intranuclear protein pool ($c_{\mathrm{in}}(t)$) arises from both direct, time-dependent nucleoplasm protein exchange as well as the time-dependent changes in the nuclear radius (and hence, volume).  We denote by  $N(t)$ the total number of protein molecules in the nucleus so that  $c_{\mathrm{in}}(t)=N(t)/V(t)$ is the intranuclear concentration of the protein molecule where $V(t)=(4/3)\pi R^{3}(t)$ is the nuclear volume. We consider the post-osmotic-shock steady state of the nucleus defined by ($c_{\mathrm{in}}^{*}, V^{*},R^{*}, N^{*}$) 
and the  deviation from steady-state by $\delta c_{\mathrm{in}}(t),\delta R(t), \delta N(t)$ as defined above. Close to steady-state, we write the dynamical equation to first order in these deviations, 
\begin{align}
    \frac{d\delta c_{\mathrm{in}}}{dt} = \underbrace{\frac{1}{V^*}\frac{d\delta N}{dt}}_{\text{protein exchange}} - \underbrace{\frac{c_{\mathrm{in}}^*}{V^*}\frac{d\delta V}{dt}}_{\text{volume variation}}.
    \label{eq:dDeltaCdt}
\end{align}
This decomposition couples the protein and nuclear radius dynamics.  The intrinsic  protein exchange occurs through the NPC whose permeabilities depend on both the active transport mechanism and the properties of the protein molecule being transported. Passive permeability decreases continuously with the molecular size, while  receptor mediated active transport can proceed at a substantially higher rate. We denote the net flux (number per unit of time) of actively transported proteins through a \textit{single} NPC as $J_p= g_{\rm NPC}(R)(k_{\rm in} c^*_{\mathrm{out}}-k_{\mathrm{out}}c_{\mathrm{in}})$. Here, $g_{\rm NPC}(R)$ is the hydraulic conductance of a single NPC at nuclear radius R, with units $\mathrm{m^3\,Pa^{-1}\,s^{-1}}$. The other parameter, $c^*_{\mathrm{out}}$, is the external protein concentration (fixed by buffer preparation), and $k_{\rm in}$ and $k_{\rm out}$ are effective kinetic coefficients; together with $g_{\rm NPC}$, they determines the rates of active protein import and export. Though they have units of pressure in this parametric approach, they do not explicitly  involve  the actual driving pressure for active transport.  Protein transport is driven by its own active, receptor-mediated kinetics and is not assumed to be the same as water permeation. This simplification means that stretching increases both the effective single-pore protein transport coefficients, to within a proportionality factor importantly given by $k_{\rm in}$ and $k_{\rm{out}}$, by the same geometric factor as the pore hydraulic conductance.  Thus, using the overall parametrization, $N_{\rm NPC} g_{\rm NPC}(R)=4\pi R^{2}\rho_{\rm NPC}^0 g_{0}$, the protein number balance becomes:
\begin{align}
 \frac{dN}{dt} = N_{\rm{NPC}} g_{\mathrm{NPC}}(R) \left(k_{\mathrm{in}}c^*_{\mathrm{out}} - k_{\mathrm{out}}c_{\mathrm{in}} \right) = 4\pi R^{2}\rho_{0}^{\rm NPC}g_{0}\left(k_{\mathrm{in}}c^*_{\mathrm{out}} - k_{\mathrm{out}}c_{\mathrm{in}} \right).
 \label{eq:dNdt}
 \end{align}
At steady state, the inward and outward fluxes balance ($k_{\rm{in}} c^*_{\mathrm{out}} = k_{\mathrm{out}}c_{\mathrm{in}}^*$). Linearizing the transport law about this steady state gives the following rate equation.
\begin{align}
\frac{d\delta N}{dt} = -4 \pi {R^{*}}^{2}\, \rho_{0}^{\rm NPC}g_{0}  \, k_{\mathrm{out}} \, \delta c_{\mathrm{in}},
\end{align}
and
\begin{align}
     \frac{1}{V^*}\frac{d\delta N}{dt} = -\frac{3\rho_{0}^{\rm NPC}g_{0}k_{\mathrm{out}}}{R^*} \delta c_{\mathrm{in}}.
     \label{eq:d_delta_N_dt}
\end{align}

The second contribution in Eq.~(\ref{eq:dDeltaCdt}) is proportional to the rate of change of nuclear volume. 
\begin{align}
    \frac{d\delta V}{dt}=4\pi \, {R^{*}}^{2}\frac{\delta R}{dt}.
    \label{eq:d_delta_V_dt_1}
\end{align}
Substitution of protein exchange (\Cref{eq:d_delta_N_dt}) and volume terms (\Cref{eq:d_delta_V_dt_1}) into the concentration balance (\Cref{eq:dDeltaCdt}) gives the linearized
protein equation in an explicit dimensional form which includes both direct protein exchange dynamics as well as the effect of the nuclear volume dynamics on the protein dynamics:
\begin{align}
     \frac{d\delta c_{\mathrm{in}}}{dt} = -\frac{3\rho_{0}^{\rm NPC}g_{0}k_{\mathrm{out}}}{R^*}\delta c_{\mathrm{in}} - \frac{3c_{\mathrm{in}}^*}{R^*} \frac{d\delta R}{dt}.
     \label{eq:d_delta_c_in_dt}
\end{align}


We now define an intrinsic time scale $\tau_{\rm p}$ for protein exchange that is independent of the mesoscale nuclear size. To do this, we write the protein export coefficient as $k_{out}=1/(\tau_{\rm p} \,c^*_{\mathrm{out}}\,g_{0})$, where $c^*_{\mathrm{out}}$ remains constant during nuclear relaxation.

\subsection*{Persistent lamina elasticity} 
Nuclear deformations are also opposed by the mechanical resistance of the nuclear lamina, a filamentous network just underneath the outermost layer of the nuclear envelope ~\cite{turgay2017molecular,lammerding2004lamin}. In general, there are two types of such mechanical responses for a viscoelastic lamina (whose mechanical response is modeled with a vanishing long-time shear modulus \cite{Swift2013,wintner2020unified}): (i) a transient viscoelastic stress that may relax through rearrangement of the lamina filaments, even at constant density
and (ii) a persistent elastic contribution that is due to changes in the average lamin density as the nuclear radius evolves in time~\cite{rowat2005characterization}. 
The persistent contribution can be typically explained by an effective two-dimensional surface-tension model that envisions the nuclear lamina as a thin, shell-like structure. This  description is validated by cryo-electron tomography, which illustrates a meshwork of lamin filaments with a characteristic filament thickness of approximately 3.5 nm ~\cite{turgay2017molecular}.
In a viscoelastic model~\cite{Swift2013,wintner2020unified} the  mechanical response of this network is  related to the change in surface density during nuclear deformation, which results in an elastic tension that opposes expansion or contraction from an ideally packed state. Lamin exchange with the lamin reservoir in the nucleoplasm has been measured to occur only at very long times of the order of hours~\cite{Goldman1992,moir2000nuclear}.  On the time scales of the osmotic shock experiments of 1 to a few hundred seconds, the number of lamin molecules remains constant and the lamina tension is written as a simple response, in terms of the relative change in lamin surface density as
\begin{align}
    \sigma_{\rm P} = K_{\rm P}\left(\frac{\rho_0}{\rho}-1\right),
    \label{eq:sigma_pers}
\end{align}
where $\sigma_{\rm P}$ is the persistent lamin tension with units $N \, m^{-1}$, $K_{\rm P}$ is the persistent surface elastic modulus with units $N \, m^{-1}$, $\rho$ is the instantaneous surface density of the  lamin molecules with units $m^{-2}$ and $\rho_0$ is the ideal lamin density of a reference system where the persistent stress vanishes. The term $\left( \frac{\rho_0}{\rho}-1\right)$ accounts for the areal strain of the lamina for time scales where the slow lamin exchange with the nucleoplasm has not yet occurred in any appreciable manner so that the number of lamin molecules in the lamina, $N_{\text{lam}}$ is constant.
 
We define a reference radius $R_0$ through the relation $\rho_0=N_{\text{lam}}/4\pi R_0^{2}$ which is not, in general,  the pre-shock or  post-shock equilibrium radius $R^*$. The persistent elastic stress may thus be non-zero in steady-state since it could be balanced by the other osmotic terms due to the PEG or  proteins. Writing $\rho_0/\rho = R^{2}/R_{0}^{2}$, \Cref{eq:sigma_pers} becomes the following expression.
\begin{align}
    \sigma_{\rm P}(R) = K_{\rm P} \, \left(\frac{R^2}{R_0^{2}}-1\right).
    \label{eq:sigma_pers_R}
\end{align}
This functional form of the $\sigma_{\text{P}}$ also reveals its geometric origin, with the laminar area written as $A=4\pi R^2$ and the reference area as $A_0 = 4\pi R_{0}^{2}$. Therefore, the term in parentheses in \Cref{eq:sigma_pers_R} is the areal strain $\varepsilon_{A}=(A-A_{0})/A_{0}$.  This surface tension is related to the osmotic pressure by the  Laplace equation: $\Pi_{\text{P}}=\frac{2\sigma_{\text{P}}}{R}$ so that
\begin{align}
    \Pi_{\text{P}}=\frac{2 K_{\rm P}}{R}\left(\frac{R^2}{R_0^{2}}-1\right).
    \label{eq:pi_pers_R}
\end{align}

To calculate how the persistent lamina tension regulates nuclear relaxation after an osmotic shock, we consider a small deviation $\delta R(t)$ of the nuclear radius from its post-shock, steady-state radius ($R^*$), 
and linearize the persistent pressure contribution \Cref{eq:pi_pers_R} around this stationary state:
\begin{align}
    \Pi_{\rm P}(R^*+\delta R) = \Pi_{\rm P}(R^*) + \left. \frac{d\Pi_{\rm P}}{dR} \right|_{R^*} \delta R + O(\delta R^2).
    \label{eq:pi_pers_R_plus_dR}
\end{align}
Following \Cref{eq:pi_pers_R,eq:pi_pers_R_plus_dR}, the first-order perturbation of the persistent pressure is: 
\begin{align}
     \delta\Pi_{\rm P} = 2K_{\rm P} \left(\frac{1}{R_0^2} + \frac{1}{R^{*2}} \right) \delta R.
     \label{eq:delta_Pi_pers}
\end{align}
We use this expression to find the linearized radius dynamics. 

Note that \Cref{eq:sigma_pers_R} gives a negative surface tension when $R<R_0$, which simply means the lamina is under compression. In reality, the lamin network when greatly compressed may buckle or lose its ability to bear compressive stress. However, since we consider only small perturbations around the steady-state, we retain \Cref{eq:sigma_pers_R} as an effective description of the lamina’s local elastic response.

\begin{figure}
    \centering
    \includegraphics[width=1.0\linewidth, keepaspectratio]{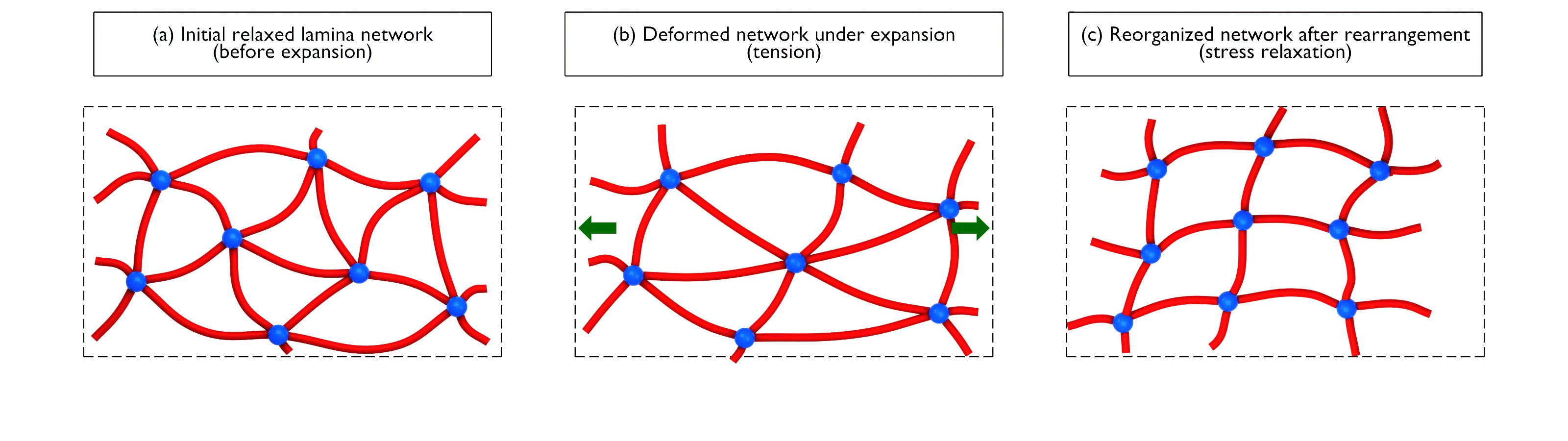}
    \caption{\textbf{Schematic representation of lamina mechanics:}
(a) Initial relaxed state of the filamentous network of the lamina.
(b) The lamina network is stretched (if the nuclear volume increases) and experiences mechanical tension when the nucleus undergoes hypo-osmotic shock. In this situation the filaments retain their original connectivity but average area per mesh size increases.
(c) The lamina filaments undergo rearrangements in response to osmotic shock that can keep the area per mesh the same but lead to altered connectivity, which reduces the mechanical tension.
}
    \label{fig:lamina}
\end{figure}

\subsection*{Transient viscoelastic response of the lamina} 
The viscoelastic response of the lamina which depends on rearrangements of the lamin molecules, even at constant density, is calculated using the Maxwell model.  This is motivated by experiments~\cite{Swift2013,wintner2020unified} which measure only the transient behavior of the nuclear lamina in nuclear aspiration experiments where the nuclear volume is approximately constant. The persistent and transient responses of the laminar filament network are shown schematically in Fig.~\ref{fig:lamina}.

In this case, the transient, Maxwell surface tension $\sigma_{\text{M}}(t)$ obeys,
\begin{align}
    \dot\sigma_{\mathrm{M}} + \frac{\sigma_{\mathrm{M}}}{\tau_{\rm M}}=K_{\rm M}\dot\varepsilon_{A},
\end{align}
where $K_{\rm M}$ is the Maxwell surface elastic modulus with dimensions of $N \, m^{-1}$, $\tau_{\rm M}$ is the Maxwell stress-relaxation time,
and $\varepsilon_{A}$ is the dimensionless areal strain. In a standard Maxwell interpretation, $\tau_{\rm M}$ represents the ratio of an effective two-dimensional viscosity to the Maxwell modulus; for simplicity we use $\tau_{\rm M}$ as a parameter which can be measured experimentally by nuclear aspiration~\cite{Swift2013,wintner2020unified}. 

Now, for the same areal strain as in the persistent branch $\varepsilon =R^{2}/R_{0}^{2}-1$, and  $\dot{\varepsilon}=2R\dot{R}/R_{0}^{2}$, we find,
\begin{align}
    \dot\sigma_{\mathrm{M}} = -\frac{\sigma_{\rm M}}{\tau_{\rm M}} + \frac{2 K_{\rm M} R}{R_{0}^{2}}\dot{R}.
    \label{eq:Maxwell1}
\end{align}
The two terms on the right-hand side have different physical interpretations.  The first term accounts for the gradual relaxation of the stress over a timescale $\tau_{\rm M}$, whereas the second term accounts for the transient stress due to the variation of nuclear surface area.

At steady state, where all the time derivatives are zero, \Cref{eq:Maxwell1} indicates that the Maxwell stress itself relaxes to zero; this is in contrast to the persistent elasticity due to the average area change of the lamina. To calculate the relaxation dynamics around this steady-state, we consider small deviations from steady-state of the nuclear radius and Maxwell stress $\delta R(t)$ (whose steady-state value is zero) and $\delta\sigma_{\rm M}(t)$ :
\begin{equation}
R(t) = R^* + \delta R(t) \quad \quad \sigma_{\rm M}(t)=\delta \sigma_{\rm M}(t).
\label{eq:R_Sigma_perturb}
\end{equation}

We now analyze small perturbations around the stationary state ($\dot R=0)$ in order to derive the linearized equation governing the transient mechanical response of the nuclear lamina. Substituting these perturbations into the Maxwell equation (\Cref{eq:Maxwell1}), we obtain
\begin{align}
    \frac{d\delta\sigma_{\rm M}}{dt} =-\frac{\delta\sigma_{\rm M}}{\tau_{\rm M}} +\frac{2K_{\rm M}R^*}{R_0^2}\frac{d\delta R}{dt}.
    \label{eq:d_delta_sigma_M_dt}
\end{align}

\section*{Dynamical matrix}
The three coupled dynamical equations governing the relaxation to steady-state corresponding to the three dynamical degrees of freedom in the system: the nuclear radius, the protein concentration in the nucleus, and the Maxwell stress, are explicitly written in the Supporting Material (SM). Together with their dimensionless forms (indicated by over-bars), they form a complete closed linear system. The non-dimensional transformations are as follows:  We  introduce the characteristic microscopic length scales $a$ and $a_{\mathrm{L}}$ which are associated with the NPC size and lamin network length, respectively. We further define their ratio by the parameter $\ell=\frac{a}{a_{L}}$. The dimensionless radii are $\bar R=R/a$, $\bar R^*=R^*/a$, and $\delta\bar R=\delta R/a$.  We define the dimensionless concentration by $\bar c_{\mathrm{PEG}}=a^3c_{\mathrm{PEG}}$, $\bar c_{\mathrm{in}}^*=a^3c_{\mathrm{in}}^*$, and $\bar c^*_{\mathrm{out}}=a^3c^*_{\mathrm{out}}$, and the dimensionless NPC reference surface density by  $\bar\rho_0^{\mathrm{NPC}}=a^2\rho_0^{\mathrm{NPC}}$.  The  protein concentration outside the nucleus, $c_{\rm{out}}^*$ is fixed by the buffer conditions.  The Maxwell stress and elastic moduli are then rescaled as $\bar\sigma_{\rm M}=a_L^2\sigma_{\rm M}/(k_BT)$, $\bar K_{\rm M}=a_L^2K_{\rm M}/(k_BT)$, and $\bar K_{\rm P}=a_L^2K_{\rm P}/(k_BT)$. Further, we define the water timescale as $\tau_{\rm w}=a^4/(\gamma k_BT)$ which is independent of nuclear size, and the dimensionless dynamical variables as  $\delta\bar R=\frac{\delta R}{a},\,\delta\bar c_{\mathrm{in}} =\frac{\delta c_{\mathrm{in}}}{c_{\mathrm{in}}^*},\,{\mathrm{and}}\, \delta\bar\sigma_{\rm M} =\frac{a_L^2}{k_BT}\delta\sigma_{\rm M}$. These degrees of freedom ($\delta\bar R(t)$, $\delta\bar c_{\mathrm{in}}(t)$, and $\delta\bar\sigma_{\mathrm M}(t)$) are put into a vector form by defining $\mathbf X(t)$
\begin{align}
    \mathbf X(t)= \begin{pmatrix} \delta\bar R\\ \delta\bar c_{\mathrm{in}}\\ \delta\bar\sigma_{\rm M} \end{pmatrix}.
\end{align}
The coupled dynamics can then be written in  matrix form
\begin{align}
    \frac{d\mathbf X}{dt}=\mathbf A\mathbf X,
    \label{dynamics1}
\end{align}
\begin{align}
\mathbf{A}=
\begin{pmatrix}
-\dfrac{2\bar K_{\rm P}\ell^2}{\tau_{\rm w}}
\left(\dfrac{1}{\bar R_0^2}+\dfrac{1}{\bar R^{*2}}\right)
&
\dfrac{\bar c_{\mathrm{in}}^*}{\tau_{\rm w}}
&
-\dfrac{2\ell^2}{\bar R^*\tau_{\rm w}}
\\[12pt]
\dfrac{6\bar K_{\rm P}\ell^2}{\bar R^*\tau_{\rm w}}
\left(\dfrac{1}{\bar R_0^2}+\dfrac{1}{\bar R^{*2}}\right)
&
-\left(
\dfrac{3\bar{\rho}_0^{\rm NPC}}
{\bar R^*\bar c^*_{\mathrm{out}}\tau_{\rm p}}
+
\dfrac{3\bar c_{\mathrm{in}}^*}
{\bar R^*\tau_{\rm w}}
\right)
&
\dfrac{6\ell^2}{\bar R^{*2}\tau_{\rm w}}
\\[12pt]
-\dfrac{4\bar K_{\rm M}\bar K_{\rm P}\bar R^*\ell^2}
{\bar R_0^2\tau_{\rm w}}
\left(\dfrac{1}{\bar R_0^2}+\dfrac{1}{\bar R^{*2}}\right)
&
\dfrac{2\bar K_{\rm M}\bar R^*\bar c_{\mathrm{in}}^*}
{\bar R_0^2\tau_{\rm w}}
&
-\left(
\dfrac{1}{\tau_{\rm M}}
+
\dfrac{4\bar K_{\rm M}\ell^2}
{\bar R_0^2\tau_{\rm w}}
\right)
\end{pmatrix}.
\label{eq:fullmatrix}
\end{align}

The first row accounts for the time dependence of the change from steady-state of the nuclear radius due to the effects of the laminar elasticity, protein concentrations, and Maxwell stress. The second row accounts for the time dependence of the change from steady-state of the  protein concentrations due to the same three effects and the last row applies to the changes in the Maxwell stress. The off-diagonal elements of $\mathbf A$ describe the coupling between changes in the nuclear radius, protein concentration, and lamina stress. The eigenvalues of this  matrix are used to calculate the characteristic relaxation rates to steady-state of the three dynamical degrees of freedom. In the next section, we use  physically motivated simplifications to identify the dominant modes governing the nuclear response following  osmotic shock.
%
\section*{Results}
\label{sec:results}
Following the construction of the coupled dynamical matrix, we now analyze the relaxation of the nucleus after an osmotic perturbation. The linearized system has three dynamic variables: nuclear radius, protein concentration, and Maxwell stress. The relaxation of each of these variables to its steady-state value is, in principle, influenced by  mechanisms related to all three dynamical degrees of freedom, rather than being solely governed by a single characteristic timescale. In order to calculate the resulting relaxation modes, we consider the solution of the form $\mathbf X(t)=\mathbf X_0 e^{\lambda t}$, where $\lambda$ is an eigenvalue of the matrix $\mathbf A$. The eigenvalues are then obtained from \Cref{dynamics1} which can be rewritten in terms of the exponential dependence of $\mathbf X(t)$ as  the characteristic equation,
\begin{align}
    \det(\mathbf A-\lambda\mathbf I)=0.
    \label{charcter1}
\end{align}
From this equation, we  obtain three eigenvalues, which determine the relaxation rates of the corresponding processes. A real negative eigenvalue indicates a stable steady state with the corresponding dynamical variable decaying exponentially towards its steady-state value. The corresponding relaxation time for a real negative eigenvalue is $-1/\lambda$. Next, we examine the eigenvalue spectrum and afterward explore different limiting regimes to identify the extent to  which water transport, protein exchange, or Maxwell stress relaxation controls the  nuclear response.

\subsection*{Asymptotic analysis of the relaxation spectrum}
 
For typical values of the microscopic length scale $a\sim 50\,\mathrm{nm}$ (characteristic NPC size) and the nuclear radius $R^*\sim 5\,\mu\mathrm{m}$, so that  the ratio $\epsilon=a/R^*\sim 10^{-2}$ is small. This allows us to expand the eigenvalues (relaxation rates) of the dynamical matrix for small values of $\epsilon$, as explicated in the SM.  To express these eigenvalues in terms of the model parameters, we use the steady-state relation of protein concentration inside and outside the nucleus, $c^*_{\mathrm{out}}=\kappa c_{\mathrm{in}}^*, \,{\rm with}\, \kappa=\frac{k_{\mathrm{out}}}{k_{\mathrm{in}}}$. An expression for  $c^*_{\rm in}$ (derived from the steady-state condition of zero total pressure difference), is written as a function of $R^*$ in the SM. Writing the eigenvalues as functions of the dimensionless radii ($\bar R^*=R^*/a=r/\epsilon$) and ($\bar R_0=R_0/a=r_0/\epsilon$),we obtain
\begin{align}
\label{eq:lambdaR}
   \lambda_{\rm R} &\simeq - \frac{2\bar K_{\rm P}\ell^2}{\tau_{\rm w}\, \bar R^{*2}}  \left[1+ \frac{\kappa C_0^2\tau_{\rm p}} {\bar{\rho}_0^{\rm NPC}\tau_{\rm w}} \right]^{-1}\left(1+\frac{1}{r_0^2} \right),    \\[6pt]
\lambda_{\rm p} &\simeq -\frac{3}{\bar R^*} \left[\frac{(1-\kappa)\bar{\rho}_0^{\rm NPC}} {\kappa\bar c_{\rm PEG}\tau_{\rm p}} + \frac{\bar c_{\rm PEG}} {(1-\kappa)\tau_{\rm w}} \right] \\
&\qquad
+ \frac{6\bar K_{\rm P}\ell^2}{\bar R^{*2}} \left(\frac{\bar R^{*2}}{\bar R_0^2}-1 \right) \left[\frac{(1-\kappa)\bar{\rho}_0^{\rm NPC}} {\kappa\bar c_{\rm PEG}^{\,2}\tau_{\rm p}} - \frac{1}{(1-\kappa)\tau_{\rm w}} \right], \\[6pt]
\lambda_{\rm M} &\simeq -\frac{1}{\tau_{\rm M}} - \frac{4\bar K_{\rm M}\ell^2} {\bar R_0^2\tau_{\rm w}}.
\end{align}
For positive elastic moduli, transport coefficients, and relaxation times, together with positive concentration parameters, all three eigenvalues are negative at this order. The post-shock stationary state is therefore linearly stable within the large-radius approximation, with deviations in the values of the  nuclear radius, protein concentration, and Maxwell stress that decay toward their stationary values.

The radial relaxation time $1/\lambda_R$, increases quadratically with the nuclear size; this is one of the important predictions of this asymptotic analysis. It is smaller by at least one order of $\epsilon=a/R^*$ than the protein and Maxwell stress relaxation rates. 
In contrast, the leading-order term  in the protein relaxation time $1/\lambda_p$, increases linearly with $R^*$. 
Thus, the radial relaxation time becomes progressively longer than protein concentration relaxation as the nuclear size increases, while the Maxwell stress relaxation time remains fixed. We note, however, that the various modes have intrinsic, ``microscopic'' time scales ($\tau_{\rm w}$, $\tau_{\rm p}$, and $\tau_{\rm M}$), which are independent of the nuclear radius. Our perturbation expansion is appropriate when these times are all of the same order of magnitude; if they differ by a very large factor of order $R^*/a$, a different perturbation analysis must be considered. We also note that the results presented here are for the limiting case where the density of NPC, $\rho_0^{\rm{NPC}}$, is fixed as the nuclear radius changes size.  Since protein transport is governed by the total number of NPC per unit \textit{volume}, when $\rho_0^{\rm{NPC}}$ is constant, the total number of NPC per unit \textit{volume} scales as $1/R^*$. This  explains why the leading-order term  for the  relaxation rate of the protein concentrations scales as $1/R^*$.

In general, the experimental relaxation dynamics of the nucleus involves the contribution from all three eigenvalues presented above. For example, the nuclear radius relaxes to its steady-state value as:  
\begin{align}
    \delta R(t) = C_{\rm R} e^{\lambda_{\rm R} t} + C_{\rm p} e^{\lambda_{\rm p} t} + C_{\rm M} e^{\lambda_{\rm M} t},
\end{align}
where the coefficients  $C_{\rm R}$, $C_{\rm p}$, and $C_{\rm M}$ are determined from initial conditions and from the eigenvector projections of the radial, protein and Maxwell modes. These coefficients specify the contributions of each relaxation mode to the nuclear radius response. In the large radius limit we found that $\lambda_{\rm R} \ll \lambda_{\rm M}, \lambda_{\rm p}$, so the protein and Maxwell contributions to $\delta R(t)$ decay more rapidly, and the nuclear response is, at long enough times, a single exponential:
\begin{align}
    \delta R(t) \simeq C_R e^{-\lambda_R \, t}.
\end{align}

We note that Eq.~\ref{eq:lambdaR} for the radial relaxation time contains a factor of $1+(R^*/R_0)^2$ but since we expect those two radii to be of the same order of magnitude,  we have only considered the leading-order terms in $R^*$ in our perturbation analysis.  This identifies the leading scaling contributions (e.g., terms of order \(R^*\), \((R^*)^2\), etc.) as \(R^*\) varies. However, because the dimensionless prefactors also depend on \(R^*\), these contributions do not necessarily follow strict power laws.  If the nuclear radius $R^*$ and $R_0$ are of the same order, the scaling argument remains a reasonable approximation.   We do not expect the nuclei to swell to scales much larger than $R_0$ since that would introduce very high energy deformations of the lamina. 
\section*{Discussion}
\label{sec:discussion}
This paper analyzes a minimal theoretical framework to predict how the dynamics of  nuclear relaxation following an osmotic shock scales with the steady-state nuclear size. We demonstrate that the nuclear relaxation is not merely a hydraulic response of the nuclear envelope; rather, it involves coupled transport-mechanical processes, on different timescales. Water permeation that changes the nuclear volume and is coupled to the laminar mechanics, is also coupled to the  concentrations of actively transported proteins. Our analysis identifies three dynamical relaxation eigenvalues (times) as the system relaxes to its new steady-state after osmotic shock: a  radius mode, a mode associated with protein exchange and one due to viscoelastic stress relaxation.

An important finding of our analysis is the distinction between the intrinsic, ``microscopic'' timescales of the underlying processes and the observed, mesoscale relaxation time of the nuclear radius  which varies with the steady-state radius. The characteristic time associated with the radial dynamics is not determined solely by water permeation through the nuclear envelope but also by how strongly the nucleus resists deformation which varies with the nuclear size. This is governed by the laminar mechanics that in our viscoelastic model, involves the persistent laminar elasticity as well as the viscoelastic response of the lamina which decays to zero at long times ~\cite{Swift2013,wintner2020unified}. In addition,  protein-associated dynamical modes account for the relaxation of the  protein concentrations which is also coupled to the nuclear volume.   Accordingly, relaxation times of the nuclear size do not correspond only to the ``microscopic'' intrinsic timescales of individual transport or mechanical processes.

For this reason we find  that in the asymptotic limit of large radii relative to the NPC scale ($R^* \gg a$), the dynamic relaxation time of the radius varies quadratically with nuclear dimension.  The protein relaxation time  increases linearly with size, while the relaxation time of the Maxwell stress of the lamina has a finite value with small corrections in $a/R^*$.  In the long-time limit, the radial mode generally dominates the dynamics. This is the case when all three ``microscopic'' relaxation times $\tau_{\rm w}, \tau_{\rm p} \;{\text{and}}\; \tau_{\rm M}$ are of the same order of magnitude.  If they differ by factors comparable to $R^*/a$, those details may change the hierarchy of time scales. 

It is important to note that the nuclear dynamical response depends on how the water permeation and protein transport through NPC vary as the nuclear size changes. We examined   two limiting cases: (1) In the main text of the paper, our model treats the case where the hydraulic conductance per unit nuclear surface area remains constant as the nuclear radius changes following osmotic shock. Since, in this case, the total hydraulic conductance ($N_{\rm NPC}g_{\rm NPC}=4\pi R^2\rho_0^{\rm NPC}g_0$) varies quadratically with the radius, as does the differential change in volume with time ($\frac{dV}{dt}\propto R^2 \, dR/dt$), the effective hydraulic coefficient ($\gamma=\rho_0^{\rm NPC}g_0$) is independent of nuclear radius (\Cref{dynamicsgeneral}). (2) In the Supporting Material (SM) we consider the case of a constant number of NPC with \textit{constant} single-pore conductance as the nuclear radius changes. This modifies the effective hydraulic conductance per unit surface area in the equation for the nuclear radius (see SM) since the differential nuclear radius change has an extra factor of $R_0^2/R^{*2}$ (\Cref{dynamicsgeneral} with $N_{NPC}\, g_{\rm{NPC(R)}}=4 \pi R_0^2 \, \rho_0 g_0$) with $R_0$ a constant reference radius, $\rho_0$ a constant reference NPC density and $g_0$ the constant NPC hydraulic conductance for this case). All the expressions for the eigenvalues (and its inverse for the relaxation times) of case (1) apply, but with an additional factor of $R_0^2/R^{*2}$. Formally, this adds an extra factor of $1/R^{*2}$ to all the eigenvalues which increases the formal dependence of  the leading scaling  in the radial relaxation rate to $1/R^{*4}$ and in the protein concentration relaxation rate to $1/R^{*3}$.  However, because the prefactor in case (2) is $R_0^2/R^{*2}$ which is of order unity and not the much smaller factor of order $a^2/R^{*2}$, the magnitudes of the relaxation rates and times should be similar in cases (1) and (2).
Earlier studies have shown that the abundance of NPC ~\cite{jevtic2019nucleoporin} and organization ~\cite{Bai2025} can affect  nucleo-cytoplasmic transport as well as the nuclear size. Furthermore, it is possible that the mechanical forces induced by osmotic stress modify the permeability of the individual NPC~\cite{hoffmann2025nuclear,Zimmerli2021}.
This suggests a possible physical mechanism for   case (1), where  the individual NPC conductance  increases with nuclear stretch.  In contrast, in case (2), both the number of NPCs and each individual hydraulic conductance remain unaltered as the nucleus changes size.

Our predictions can be useful in the analysis of experiments in which osmotic stress is induced by changing the PEG concentration. The dynamics would then follow the relaxation times of the nuclear radius as it approached the steady-state due to the change in the PEG concentration. Earlier experiments have demonstrated that  osmotic shock could affect both nuclear size and nucleocytoplasmic transport~\cite{finan2011osmotic,granero2024nucleocytoplasmic}.  Since the model contains quite a few microscopic parameters such as the microscopic time constants and elastic moduli, we have focused on how the relaxation times \textit{scale} with the steady-state nuclear radius.  This is directly measurable in experiments and is more robust than detailed numerical calculations which require assumptions concerning the microscopic parameters.

One parameter that enters our theory is the mechanical equilibrium radius, $R_0$ of the nucleus (for a fixed number of lamin molecules) where the persistent laminar stress vanishes. Although the stationary radius can be measured in an experiment,  measurement of the reference radius is not straightforward. It might be estimated from nuclear deformation experiments such as micropipette or osmotic swelling of a single nucleus. By tracking the deformations of the nucleus under different stresses and fitting these results with an appropriate elastic-shell model, one can estimate the reference radius, $R_0$. This reference radius  is a constant and our expansions assume that the steady-state radius, $R^*$, is not too close to $R_0$, so that factors of $1-(R^*/R_0)^2$ are of order unity.  However, we note that in our scaling analysis in powers of $\epsilon=a/R^*$, when  $1-(R^*/R_0)^2$  is close to zero and no longer of the order of  unity, the scaling terms become even smaller.  We therefore keep the leading order terms in $\epsilon$ where the factor of $1-(R^*/R_0)^2$  turns out to not significantly change that scaling. 

One limitation of the present model and analysis is that the eigenvalues and timescales are explicitly calculated only for small deviations of the dynamical degrees of freedom from their steady-state values.  However, the experiments can be readily analyzed in this limit to compare measured relaxation times with our predictions, including the dependence on $R^*$ which can be varied by changing the PEG concentration (see \Cref{eq:Delta_P2} at steady-state when $\Delta \Pi=\Pi_{\rm M}=0$ and $R=R^*$).  The model only considers the mechanical response in terms of the interplay between persistent elastic and Maxwell viscoelastic stress in a simplified description. It does not explicitly consider the microscopic origins of those terms due to  molecular-scale lamin filament stretching, rearrangement, or cross-link reorganization. Additionally, the present model assumes a viscoelastic response of the nuclear lamina to changes in its surface area over the observed timescales. As mentioned above, our model does not  explain microscopically how mechanical stress alters the size and transport properties of individual NPCs but rather simply considers two limiting cases for their hydraulic conductance.

In summary, the size-dependent relaxation times of the nuclear size reflect a rich set of physical processes, including water transport, laminar mechanics and  protein transport.  Measurements of the dynamics of the nuclear size following osmotic shock may delineate the three distinct time scales that arise from the coupling of nuclear volume to these processes. These can be discerned by plotting the relative change in nuclear size, $(R(t)-R^*)/(R(0)-R^*)$ as a function of the logarithm of the observation time. Due to their different dependence on the steady-state radius $R^*$, this logarithmic plot may exhibit the features associated with the three relaxation times (slow, intermediate and fast) as shown schematically in Fig.~\ref{fig:figure1}.  






\nocite{*}





\section*{Author Contributions}

All three authors formulated the model and examined the underlying biophysics.  BM and SS performed the calculations.  All  three authors participated in the writing and revisions of the manuscript.

\section*{Acknowledgments}

We are grateful to the Perlman Family Foundation for their historic generosity in support of this research.



\bibliography{references}


\section*{Supplementary Material}

An online supplement to this article can be found by visiting BJ Online at \url{http://www.biophysj.org}.

\end{document}


\maketitle

In this Appendix, we present the perturbative derivation of the relaxation eigenvalues (whose inverses are the relaxation times) for (1) The case of constant hydraulic conductance per unit nuclear surface area and (2) The case of constant total hydraulic conductance with fixed, single-pore conductance. The corresponding results are summarized in the main text.

\section{Constant hydraulic conductance per unit nuclear surface area:  Case (1)}
\subsection{Coupled dynamics of dimensionless degrees of freedom}
In the main text, we considered three coupled mechanisms that govern  the evolution of the response of the nucleus after an osmotic shock: water-driven changes of the nuclear volume (radius), the exchange of osmotically active proteins through nuclear pore complexes (NPC), and the  viscoelastic relaxation of the lamina. While these mechanisms might act on different timescales, their interplay determines the overall relaxation dynamics of the nucleus. We now formulate the linearized equations presented in the main text (\Cref{eq:d_delta_c_in_dt,eq:d_delta_sigma_M_dt}) in dimensionless form to examine the collective regulation of nuclear relaxation by these processes.  We write them in  a matrix representation to identify the characteristic decoupled relaxation modes of the coupled system as the eigenvalues of the dynamical matrix.

\subsubsection{Dimensionless radius dynamics}
We first linearize the radius dynamics equation (\Cref{eq:R_dot}). After substitution of the contributions to the osmotic pressure difference from the persistent laminar tension  ($\delta \Pi_{\rm P}$   from \Cref{eq:delta_Pi_pers}) and the Maxwell stress term ($\delta \sigma_{\rm M}$  from  \Cref{eq:d_delta_sigma_M_dt}), the radius dynamics is: 
\begin{align}
    \frac{d\delta R}{dt} = \gamma\left[k_BT\,\delta c_{\mathrm{in}} - 2K_{\rm P}\left(\frac{1}{R_0^2}+\frac{1}{R^{*2}} \right)\delta R - \frac{2}{R^*}\delta\sigma_{\rm M} \right]
    \label{eq:d_delta_R_dt_2}
\end{align}
To express the equation in dimensionless form, we introduce a characteristic length associated with the NPC size, $a$. We also define a  water-transport timescale that depends on a single NPC (and not on the nuclear size) $\tau_{\rm w}=\frac{a^4}{\gamma k_BT}$. We also introduce the following dimensionless variables: 
\begin{equation}
    \bar R=\frac{R}{a} \quad \delta\bar R=\frac{\delta R}{a} \qquad \delta\bar R^*=\frac{R^*}{a}.
    \label{eq:rescaleR}
\end{equation} 
We rescale the change in the time-dependent concentration relative to its steady-state value, ($\delta c_{\rm in}(t)$), by the value of the steady-state intranuclear concentration $c_{\rm in}^*$:  
\begin{equation}
   \delta\bar c_{\rm in} = \frac{\delta c_{\rm in}}{c_{\rm in}^*}.
   \label{eq:rescalecin}
\end{equation} We further define the dimensionless steady-state concentration as $\bar c_{\rm in}^*=a^3c_{\rm in}^*$. 

The scaling of the elastic constants related to the deformations of the lamina involves the characteristic length scale  which is associated with the microscopic length of the lamin network $a_L$.  The dimensionless persistent modulus  and the Maxwell modulus are:   $\bar K_{\rm P}=\frac{K_{\rm P} a_L^2}{k_BT}$ and  $\delta\bar\sigma_{\rm M} =\frac{a_L^2}{k_BT}\delta\sigma_{\rm M}$ respectively. These dimensionless moduli characterize the strength of the mechanical energies relative to the thermal energy scale. We substitute these definitions into the linearized radial equation (\Cref{eq:d_delta_R_dt_2}) and introduce the dimensionless parameter $\ell=a/a_L$, the ratio of the two microscopic lengths. This ratio is independent of the nuclear radius and is of order unity. Thus,
\begin{align}
    \frac{d\delta\bar R}{dt} = \frac{1}{\tau_{\rm w}} \left[ \bar c_{\rm in}^*\delta\bar c_{\mathrm{in}} - 2\bar K_{\rm P}\ell^2 \left(\frac{1}{\bar R_0^2} + \frac{1}{\bar R^{*2}} \right)\delta\bar R - \frac{2\ell^2}{\bar R^*} \delta\bar\sigma_{\rm M} \right].
    \label{eq:d_delta_bar_R_dt_1}
\end{align}
In this equation, the relaxation rate is determined by $1/\tau_{\rm w}=a^4/(\gamma k_BT)$ where $\gamma=g_0 \rho_0$ as defined in the main text.  We deliberately keep the time variable $t$  in these equations since we want to relate it to the water, protein (to be defined) and Maxwell time scales which are ``microscopic'' in the sense that they are independent of the nuclear size. Therefore, each term in the matrix has the dimensions of an inverse time, which allows us to determine the eigenvalues directly in terms of the  ``microscopic'' time scales.

\subsubsection{Dimensionless protein concentration dynamics}
We next consider the intranuclear protein concentration equation (\Cref{eq:d_delta_c_in_dt}). To characterize the transport process through NPC, we introduce a ``microscopic'' protein-transport timescale $\tau_{\rm p}$ which does not scale with the nuclear size or number of NPC. Since the effective protein export coefficient parameter ($k_{\rm out}$) has dimension of volume per unit time, we define the characteristic protein time scale $\tau_{\rm p}$ by the relation: $k_{\rm out}= 1/(\tau_{p}c_{\rm out}^{*}g_{0})$ .  Here $c_{\rm out}^{*}$ denotes the constant protein concentration of the buffer, which is fixed by preparation of the buffer. By setting the time derivative in \Cref{eq:dNdt} equal to zero we obtain the steady-state relation between the protein concentration outside and within the nucleus:
\begin{equation}
    c_{\rm out}^*=\kappa c_{\rm in}^* \qquad \kappa=k_{\rm out}/k_{\rm in}
    \label{eq:kappadef}
\end{equation}
 where $c_{\rm in}^*$ is the steady-state intranuclear protein concentration. At steady-state, the total pressure difference vanishes ($\Delta \Pi =0$ in \Cref{eq:Delta_P2}), with $R=R^*$ and the Maxwell contribution fully relaxed ($\sigma_{\rm M}^* =0$). This results in: 
\begin{align}
    c_{\rm in}^* = \frac{1}{1-\kappa} \left[c_{\rm PEG} + \frac{2K_{\rm P}}{k_BT R^*} \left(\frac{R^{*2}}{R_0^2} - 1 \right) \right]
    \label{eq:c_in_from_balance}
\end{align}

This expression for $c_{\rm in}^*$ is, \textit{in fact}, an equation for the steady-state nuclear radius $R^*$ since the protein concentration in the buffer is fixed at $c_{\rm out}^*$ which fixes $c_{\rm in}^*$ by the ratio of the kinetic coefficients (\Cref{eq:kappadef}). We recall the previous scalings of \Cref{eq:rescaleR} and \Cref{eq:rescalecin} as well as the definition of the protein time scale, $k_{\rm out}= 1/(\tau_{p}c_{\rm out}^{*}g_{0})$.  In addition, we write the dimensionless PEG and steady-state protein concentrations as $\bar c_{\rm{PEG}}=c_{\rm{PEG}} \, a^3$, $\bar c_{\rm{in}}^*=c_{\rm{in}}^* \, a^3$, $\bar c_{\rm{out}}^*=c_{\rm{out}}^* \, a^3$    so that the time dependence of the linearized concentration of proteins within the nucleus, (\Cref{eq:d_delta_c_in_dt}) becomes:
\begin{align}
    \frac{d\delta\bar c_{\rm in}}{dt} = -\frac{3\bar{\rho}_0^{\rm NPC}} {\bar R^*\bar c_{\rm out}^*\tau_{\rm p}} \delta\bar c_{\rm in} - \frac{3}{\bar R^*} \frac{d\delta\bar R}{dt}.
    \label{eq:d_delta_Cin_bar_dt}
\end{align}
Here $\bar{\rho}_0^{\rm NPC}=a^2\rho_0^{\mathrm{NPC}}$ is the dimensionless surface density. After substituting the time derivative of the radius from \Cref{eq:d_delta_bar_R_dt_1}, we obtain,
\begin{align}
    \frac{d\delta\bar c_{\rm in}}{dt} = \frac{6\bar K_{\rm P}\ell^2} {\bar R^*\tau_{\rm w}} \left(\frac{1}{\bar R_0^2} + \frac{1}{\bar R^{*2}} \right) \delta\bar R - \left[\frac{3\bar{\rho}_0^{\rm NPC}} {\bar R^*\bar c_{\rm out}^*\tau_{\rm p}} + \frac{3\bar c_{\rm in}^*} {\bar R^*\tau_{\rm w}} \right] \delta\bar c_{\rm in} + \frac{6\ell^2} {\bar R^{*2}\tau_{\rm w}} \delta\bar\sigma_{\rm M} .
\label{eq:d_delta_bar_c_in_dt_3}
\end{align}
This equation demonstrates that the intranuclear protein concentration relies on both the NPC-mediated transport and nuclear size as well as on the transient Maxwell stress.

\subsubsection{Dimensionless Maxwell dynamics}
We now  rescale the Maxwell equation. Using the dimensionless quantities $\bar{\sigma}_{\rm M}=\frac{a_L^2}{k_BT}\sigma_{\rm M}, \bar K_{\rm M}=\frac{a_L^2}{k_BT}K_{\rm M}$ and $\bar{R}$, we obtain from \Cref{eq:d_delta_sigma_M_dt}
\begin{align}
     \frac{d\delta\bar\sigma_{\rm M}}{dt} = -\frac{\delta\bar\sigma_{\rm M}}{\tau_{\rm M}} + \frac{2\bar K_{\rm M}\bar R^*}{\bar R_0^2} \frac{d\delta\bar R}{dt}.
     \label{eq:d_delta_bar_sigma_M_dt}
\end{align}
This expression also retains the physical interpretation of the Maxwell law: the existing transient stress intrinsically relaxes through lamin network rearrangement at rate $1/\tau_{\rm M}$ while the radial areal strain progressively generates new stresses.  Substituting the dimensionless form of the radial dynamic equation \Cref{eq:d_delta_bar_R_dt_1} into \Cref{eq:d_delta_bar_sigma_M_dt} then gives 
\begin{align}
     \frac{d\delta\bar\sigma_{\rm M}}{dt} = -\frac{4\bar K_{\rm M}\bar K_{\rm P}\bar R^*\ell^2} {\bar R_0^2\tau_{\rm w}} \left(\frac{1}{\bar R_0^2} + \frac{1}{\bar R^{*2}} \right)\delta\bar R + \frac{2\bar K_{\rm M}\bar R^*  \bar c_{\rm in}^*} {\bar R_0^2\tau_{\rm w}} \delta\bar c_{\mathrm{in}} - \left(\frac{1}{\tau_{\rm M}} + \frac{4\bar K_{\rm M}\ell^2} {\bar R_0^2\tau_{\rm w}} \right)\delta\bar\sigma_{\rm M}. 
     \label{eq:d_delta_bar_sigma_M_dt_3}
\end{align}

\subsection{Relaxation times}

 One can solve the characteristic polynomial of the complete matrix of Eq.~(\ref{eq:fullmatrix}) and \Cref{charcter1} for the eigenvalues, although the resulting expressions are complicated and do not clearly identify the underlying physical mechanism governing the  relaxation rates. Here, we adopt a perturbative approach based on the fact that the nuclear radius (of order 5$\mu\rm m$)  is much larger than the microscopic length associated with NPC size, $a$ (of order 10-50nm). This gives simpler expressions for the eigenvalues and the dominant contribution of each eigenmode. We introduce a small parameter $\epsilon\ll1$ which is the ratio of the NPC scale $a$ to the steady-state nuclear size, $\epsilon=a/R^*=1/\bar R^*$.  We also write $\bar R_0=\frac{r_0}{\epsilon}$, where $r_0=\epsilon R_0/a$ is the rescaled dimensionless reference radius and expected to be of order 1, since $R^*$ cannot deviate too largely from its optimal value (for a fixed number of lamin proteins) from $R_0$ without introducing extreme high-energy defects in the lamina.  \Cref{eq:c_in_from_balance} for the steady-state concentration can be written as: 
\begin{align}
    \bar c_{\mathrm{in}}^* = C_0+\epsilon \, C_1,
    \label{eq:C0_C1}
\end{align}
where we define 
\begin{align}
    C_0= \frac{\bar c_{\rm PEG}}{1-\kappa}, \qquad C_1= \frac{2\bar K_{\rm P}\ell^2}{1-\kappa} \left(\frac{1}{r_0^2}-1 \right).
    \label{eqapp:C0C1}
\end{align}
with $r_0$ of order unity, but not necessarily equal to one. Furthermore, using $\bar c_{\mathrm{out}}^* = \kappa \bar c_{\mathrm{in}}^*$ we obtain,
\begin{align}
    \bar c_{\mathrm{out}}^* = \kappa\left(C_0+\epsilon C_1\right).
\end{align}
Substituting these relations into the coupled dynamical equations, we obtain an expansion of the  dynamical matrix of Eq.~(\ref{eq:fullmatrix}) in powers of the small parameter $\epsilon=a/R^*$:
\begingroup
\small
\setlength{\arraycolsep}{2pt}
\renewcommand{\arraystretch}{1.0}

\begin{equation}
\mathbf A(\epsilon)=
\begin{pmatrix}
-\frac{2\bar K_{\rm P}\ell^2\epsilon^2}{\tau_{\rm w}}
\left(\frac{1}{r_0^2}+1\right)
&
\frac{C_0+\epsilon C_1}{\tau_{\rm w}}
&
-\frac{2\ell^2\epsilon}{\tau_{\rm w}}
\\[6pt]
\frac{6\bar K_{\rm P}\ell^2\epsilon^3}{\tau_{\rm w}}
\left(\frac{1}{r_0^2}+1\right)
&
-\left[
\frac{3\bar{\rho}_0^{\rm NPC}\epsilon}
{\kappa(C_0+\epsilon C_1)\tau_{\rm p}}
+\frac{3\epsilon(C_0+\epsilon C_1)}
{\tau_{\rm w}}
\right]
&
\frac{6\ell^2\epsilon^2}{\tau_{\rm w}}
\\[6pt]
-\frac{4\bar K_{\rm M}\bar K_{\rm P} \ell^2\epsilon^3}
{r_0^2\tau_{\rm w}}
\left(\frac{1}{r_0^2}+1\right)
&
\frac{2\bar K_{\rm M} \, \epsilon(C_0+\epsilon C_1)}
{r_0^2\tau_{\rm w}}
&
-\left[
\frac{1}{\tau_{\rm M}}
+\frac{4\bar K_{\rm M}\ell^2\epsilon^2}
{r_0^2\tau_{\rm w}}
\right]
\end{pmatrix}.
\label{eq:matrix_epsilon}
\end{equation}

\endgroup

The different orders of $\epsilon$ in the above matrix indicate that different coefficients vary differently with nuclear size. In particular, the diagonal elements, which are associated with radius, protein concentration, and Maxwell stress, scale respectively as $A_{11}=\mathcal{O}(\epsilon^2), A_{22}=\mathcal{O}(\epsilon) \,\text{and}\, A_{33}=-\frac{1}{\tau_{\rm M}}+\mathcal{O}(\epsilon^2)$, provided that the dimensionless PEG concentration and hence $C_0$ are significantly greater than order $\epsilon$. For large steady-state radii, i.e., $\epsilon\to0$, the diagonal elastic contribution of the radial dynamic equation approaches zero, as it is proportional to $\epsilon^{2}$. Similarly, the diagonal protein transport contribution vanishes linearly with $\epsilon$. In contrast, the diagonal Maxwell relaxation rate $\frac{1}{\tau_{\rm M}}$ remains finite. This indicates that the radius-associated relaxation rate is slower than the relaxation rates of the protein concentrations ($\sim \epsilon $) and Maxwell stress (a constant plus terms of order $\epsilon^2$) when $R^* \gg a$.  However, those diagonal elements alone do not determine the eigenvalues, and therefore we calculate the eigenvalues using a perturbation expansion for small $\epsilon$  to systematically estimate the relaxation rates. 

To analyze the relaxation rate systematically, we expand the dynamical matrix in powers of  $\epsilon \ll 1$,
\begin{align}
  \mathbf A = \mathbf A^{(0)} +\epsilon\mathbf A^{(1)} +\epsilon^2\mathbf A^{(2)} + \mathcal{O}(\epsilon^3).
\end{align}
Here, $\mathbf{A}^{(n)}$ represents the coefficient matrix associated with the $\epsilon^n$ term. The corresponding eigenvalues are similarly expanded as
$$\lambda_i = \lambda_i^{(0)} + \epsilon\lambda_i^{(1)} + \epsilon^2\lambda_i^{(2)} + \mathcal{O}(\epsilon^3),$$where $\lambda_i^{(0)}$ is the leading-order eigenvalue, and $\lambda_i^{(1)}$ and $\lambda_i^{(2)}$ are the first- and second-order corrections, respectively.

\subsubsection{Zeroth-order matrix and relaxation spectrum}
We then begin with the zeroth-order approximation by isolating $\mathcal{O}(0)$ terms in $\epsilon$ in the dynamical matrix. This yields the leading-order term, 
\begin{align}
    \mathbf{A}^{(0)}
=
\begin{pmatrix}
0 & \dfrac{\bar c_{\rm PEG}} {(1-\kappa)\tau_{\rm w}} & 0 \\[8pt]
0 & 0 & 0 \\[8pt]
0 & 0 & -\dfrac{1}{\tau_{\rm M}}
\end{pmatrix}.
\label{eq:npc_dens_A0}
\end{align}
Evaluating the determinant gives the corresponding leading-order eigenvalues,
\begin{align}
\lambda_{\rm R}^{(0)}=0, \qquad \lambda_{\rm p}^{(0)}=0, \qquad \lambda_{\rm M}^{(0)}=-\frac{1}{\tau_{\rm M}}.
\end{align}
Here, the subscripts $R$, $p$, and $M$ denote the relaxation modes associated with nuclear radius, protein transport, and Maxwell stress, respectively. This illustrates that to lowest order in $\epsilon$, only the Maxwell stress mode retains a finite relaxation rate in the asymptotic large-nucleus limit. The radius and protein concentration eigenvalues vanish at this order (with formally infinite relaxation times). However, the zero eigenvalue of these two modes does not automatically represent an instability. Instead, it indicates that these modes are parametrically smaller and may appear only at higher orders in $\epsilon$.

\subsubsection{First-order correction}
When we include terms of linear order in $\epsilon$, the dynamic matrix contains two new off-diagonal elements: $A_{13}^{(1)} = -\frac{2\ell^2}{\tau_{\rm w}}\, \text{and}\, A_{32}^{(1)} = \frac{2\bar K_{\rm M}}{r_0^2\tau_{\rm w}}$ respectively. In addition, the protein concentration mode acquires a diagonal contribution at this order, $A_{22}^{(1)} = -3\left[\frac{\bar{\rho}_0^{\rm NPC}} {\kappa C_0\tau_{\rm p}} + \frac{C_0}{\tau_{\rm w}} \right]$ while $A_{12}$ has a first-order correction $C_1/\tau_{\rm w}$.  The corresponding dynamic matrix then becomes,
 \begin{align}
    \mathbf A^{[1]}=\mathbf A^{(0)}+\epsilon\mathbf A^{(1)}
=
\begin{pmatrix} 
0 & \dfrac{C_0 + \epsilon C_1}{\tau_{\rm w}} & -\dfrac{2\ell^2}{\tau_{\rm w}} \\[10pt]
0 & -3 \epsilon\left[\dfrac{\bar{\rho}_0^{\rm NPC}} {\kappa C_0\tau_{\rm p}} + \dfrac{C_0}{\tau_{\rm w}} \right] & 0 \\[12pt]
0 & \epsilon\dfrac{2\bar K_{\rm M} C_0} {r_0^2\tau_{\rm w}} & 0
\end{pmatrix}.
\label{eq:npc_dens_Atrunc1}
 \end{align}
Despite the two off-diagonal elements in the first-order dynamical matrix, the eigenvalues of the radial and Maxwell stress modes remain unchanged relative to zero order in $\epsilon$, while the protein concentration mode now includes a term linear in $\epsilon$:
\begin{align}
    \lambda_{\rm R}=0,\qquad \lambda_{\rm p}=-3\epsilon \left[\frac{(1-\kappa)\bar{\rho}_0^{\rm NPC}} {\kappa \bar c_{\rm PEG}\tau_{\rm p}} + \frac{\bar c_{\rm PEG}} {(1-\kappa)\tau_{\rm w}} \right],\qquad \lambda_{\rm M}=-\frac{1}{\tau_{\rm M}},
\end{align}

\subsubsection{Second-order correction}
At second order in $\epsilon$, the additional contributions to the dynamical matrix (\Cref{eq:matrix_epsilon}) are,
\begin{align}
\mathbf A^{(2)} = 
\begin{pmatrix} 
-\dfrac{2\bar K_{\rm P}\ell^2}{\tau_{\rm w}} \left(1+\dfrac{1}{r_0^2} \right) & 0 & 0 \\[12pt] 
0 & 3C_1 \left[\dfrac{\bar{\rho}_0^{\rm NPC}} {\kappa C_0^2\tau_{\rm p}} - \dfrac{1}{\tau_{\rm w}} \right] & \dfrac{6\ell^2}{\tau_{\rm w}} \\[14pt] 
0 & \dfrac{2\bar K_{\rm M} C_1} {r_0^2\tau_{\rm w}} & -\dfrac{4\bar K_{\rm M}\ell^2} {r_0^2\tau_{\rm w}} 
\end{pmatrix},
\end{align}
and the complete dynamical matrix to this order is, 
\begin{align}
    \mathbf A^{[2]} = \mathbf A^{(0)} +\epsilon\mathbf A^{(1)} +\epsilon^2\mathbf A^{(2)}.
\end{align}
 The corresponding eigenvalues of $\mathbf A^{[2]}$,
\begin{align}
     \lambda_{\rm R} &= -\epsilon^2 \frac{2\bar K_{\rm P}\ell^2}{\tau_{\rm w}} \left(\frac{1}{r_0^2}+1 \right), \label{eq:appendixeigen1} \\ 
 \lambda_{\rm p} &= -3\epsilon \left[\frac{\bar{\rho}_0^{\rm NPC}} {\kappa C_0\tau_{\rm p}} + \frac{C_0}{\tau_{\rm w}} \right] + 3\epsilon^2C_1 \left[\frac{\bar{\rho}_0^{\rm NPC}} {\kappa C_0^2\tau_{\rm p}} - \frac{1}{\tau_{\rm w}} \right] , \label{eq:appendixeigen2} \\
 \lambda_{\rm M} &= -\frac{1}{\tau_{\rm M}} -\epsilon^2 \frac{4\bar K_{\rm M}\ell^2}{r_0^2\tau_{\rm w}}.
\label{eq:appendixeigen3}
\end{align}
These results show that the radial eigenvalue, which vanishes at zeroth and first order, acquires its first nonzero contribution at second order. In contrast, the protein mode receives an additional $\mathcal{O}(\epsilon^2)$ correction and the Maxwell mode acquires a finite-size correction to its intrinsic relaxation rate.

It is important to note that, although the second-order truncated matrix predicts the correct quadratic scaling of $\lambda_{\rm R}$ as a function of $\epsilon$, this does not yet represent the complete expression for the radial eigenvalue at \(\mathcal{O}(\epsilon^2)\). As seen from the order structure of the full dynamical matrix in \Cref{eq:matrix_epsilon}, the coupling of the radial perturbation to the protein concentration first appears through $A_{21}=\mathcal{O}(\epsilon^3)$. Although this matrix element is of third order, its contribution to the characteristic equation is divided by the diagonal  term $A_{22}$ in the matrix  which is linear in $\epsilon$ and thus modifies the radial eigenvalue already at $\mathcal{O}(\epsilon^2)$. Retaining this coupling gives,
\begin{align}
    \lambda_{\rm R} = -\epsilon^2 \frac{2\bar K_{\rm P}\ell^2}{\tau_{\rm w}} \left(1+\frac{1}{r_0^2} \right) \left[1+ \frac{\kappa C_0^2\tau_{\rm p}} {\bar{\rho}_0^{\rm NPC}\tau_{\rm w}} \right]^{-1} + \mathcal{O}(\epsilon^3).
\end{align}
This higher-order coupling does not change the leading scaling, $\lambda_{\rm R}\sim \mathcal{O}(\epsilon^2)$, but modifies its prefactor.


\section{Constant total hydraulic conductance with fixed single-pore conductance: Case (2)}
The nuclear volume and radius dynamics are given in the main text by \Cref{eq:dvdt_water,dynamicsgeneral}:
\begin{align}
\frac{dV}{dt} = N_{\rm NPC}(R)\,g_{\rm NPC}(R)\, \Delta \Pi \left( R,c_{\rm in},\sigma_{\rm M};t \right).
\end{align}

\begin{align}
\dot R = \frac{N_{\rm NPC}(R)g_{\rm NPC}(R)}{4\pi R^2} \Delta \Pi.
\end{align}

Model (1) presented above in the first section of the SM, considers the case where the number of NPC,  $N_{\rm NPC}$ is fixed and independent of $R$. The hydraulic conductance $g_{\rm NPC}(R)$ of one NPC is modeled as scaling with the nuclear surface area and is written as $g_{\rm NPC}(R)=g_0 \, (R/R_0)^2$ where $R_0$ is a constant reference radius and where $g_0$ is a constant hydraulic conductance of a single NPC when $R=R_0$.  This scaling is motivated by a model in which the NPC radius increases as the nuclear envelope is stretched by the osmotic pressure differences. Thus: $N_{\rm NPC}\,g_{\rm NPC}=N_{\rm NPC}\, g_0 (R/R_0)^2$. The dynamics of the nuclear radius are then written as: 
\begin{align}
\dot R = \frac{N_{\rm NPC}g_{\rm NPC}(R)}{4\pi R^2} \Delta \Pi =  \, g_0 \, \frac{N_{\rm NPC}}{4\pi R_0^2}  \Delta \Pi=\, g_0 \, \rho_0^{\rm{NPC}} \,  \Delta \Pi=\gamma \, \Delta \Pi
\label{dynamicscase1}
\end{align}
where $\rho_0^{\rm{NPC}}=N_{\rm NPC}/(4 \pi R_0^2)$ is the NPC density at the fixed reference radius $R_0$. 

Here, we explain how this scaling changes in model (2) where the NPC radius is modeled as being constant, independent of the stretch of the nuclear envelope.  We thus write: 
$g_{\rm NPC}(R)=g_0 $ with $g_0$ a constant.  Thus: $N_{\rm {NPC}}\,g_{\rm NPC}=N_{\rm NPC}\, g_0$ and the dynamical equation for the nuclear radius is written: 
\begin{equation}
\dot R = \frac{N_{\rm{NPC}}\,g_{0}}{4\pi R^2} \, \Delta \Pi 
=  \frac{N_{\rm{NPC}}g_0}{4\pi R_0^2} \, \left(\frac{R_0}{R}\right)^2 \Delta \Pi 
= g_0 \, \rho_0^{\rm{NPC}} \, \left(\frac{R_0}{R}\right)^2 \Delta \Pi 
= \gamma \left(\frac{R_0}{R}\right)^2 \, \Delta \Pi
\end{equation}
Here the density of NPC at the reference radius is again written as: $\rho_0^{\rm{NPC}}=N_{\rm NPC}/(4 \pi R_0^2)$.
This shows that the dynamics of the radius for case (2) obeys the same dynamics as case (1) (\Cref{dynamicscase1}) but with an additional prefactor of $(R_0/R)^2$.  Since the steady-state expressions for the protein concentrations and radius $R^*$ are determined by $\Delta \Pi=0$, this additional prefactor makes no change to those.  Furthermore, since the linearized equations for the relaxation of the nuclear radius are expanded for small deviations from the steady-state condition $\Delta \Pi=0$, the additional factor of $(R_0/R)^2$ expanded about $R=R^*$ will only introduce higher order terms to the lowest order expansions of the eigenvalues in the small quantity $a/R^*$, where $a$ is the NPC size.  For these lowest order terms we can therefore replace $(R_0/R)^2$ by $(R_0/R^*)^2$ which indeed will multiply all the terms in our dynamical equations.  The corresponding eigenvalues whose inverses are the relaxation times of the various modes in case (2), are then given by the lowest order terms in  Eqs.~\ref{eq:appendixeigen1}-\ref{eq:appendixeigen3} multiplied by the additional factor of $(R_0/R^*)^2$.  Formally, this adds an extra factor of $1/R^{*2}$ to all the eigenvalues which increases the formal dependence of  the leading scaling  in the radial relaxation rate to $1/R^{*4}$ and in the protein concentration relaxation rate to $1/R^{*3}$.  However, because the entire prefactor in case (2) is $R_0^2/R^{*2}$ which is of order unity and not the much smaller factor of order $a^2/R^{*2}$, the magnitudes of the relaxation rates and times should be similar in cases (1) and (2).

